\documentclass[11pt]{amsart}
\usepackage[margin=1.2in]{geometry}
\usepackage{amsmath,amssymb,mathtools}
\usepackage{booktabs}
\usepackage{graphicx}
\usepackage[hidelinks,pdftitle={Uniform Average Mixing on Paths: Computer-Assisted Certificates and Classification up to 63 Vertices},pdfauthor={Shourya Viren}]{hyperref}

\numberwithin{equation}{section}
\newtheorem{theorem}{Theorem}[section]
\newtheorem{proposition}[theorem]{Proposition}
\newtheorem{lemma}[theorem]{Lemma}
\newtheorem{corollary}[theorem]{Corollary}
\newtheorem{conjecture}[theorem]{Conjecture}
\theoremstyle{definition}
\newtheorem{definition}[theorem]{Definition}
\newtheorem{example}[theorem]{Example}
\theoremstyle{remark}
\newtheorem{remark}[theorem]{Remark}

\newcommand{\R}{\mathbb{R}}
\newcommand{\Z}{\mathbb{Z}}
\newcommand{\Q}{\mathbb{Q}}
\newcommand{\Mhat}{\widehat{M}}
\newcommand{\conv}{\operatorname{conv}}

\title[Uniform average mixing on paths]{Uniform Average Mixing on Paths: Computer-Assisted Certificates and Classification up to 63 Vertices}

\author{Shourya Viren}
\address{Department of Physics and Astronomy, University of Manchester, United Kingdom}
\email{shourya.viren@student.manchester.ac.uk}

\date{December 2026}

\begin{document}

\begin{abstract}
Given a graph with adjacency matrix $A$, let $U(t)=e^{itA}$ denote its continuous-time quantum walk and let $M(t)=U(t)\circ\overline{U(t)}$ be the corresponding mixing matrix. Uniform average mixing (UAM) asks whether there exists a probability measure $\mu$ on time such that $\int_{\mathbb{R}}M(t)\,d\mu(t)=J/n$, where $J$ is the all-ones matrix. Baptista, Coutinho and Marques established UAM for the paths $P_3$ and $P_4$, while Kang subsequently obtained positive and negative criteria for paths, leaving $P_8$ as the first unresolved case.

We prove that $P_8$ has UAM by constructing an explicit certificate consisting of seventeen rational sampling times and strictly positive weights. Its validity is established through exact algebra and interval arithmetic in three independent implementations. Applying the same method, we obtain certificates for sixteen further paths. Together with Kang's results, these settle the classification for all paths $P_n$ with $2\leq n\leq 63$: UAM holds precisely when no parity collision occurs among the associated Bohr frequencies. We also show that every certified case admits a compactly supported smooth sampling density. Finally, we identify a limitation of the one-parameter phase-ramp construction at $q=9$ and formulate the conjecture that parity collisions are the only obstruction for paths of arbitrary size.
\end{abstract}

\maketitle

\section{Introduction}\label{sec:intro}

\subsection{The problem}
Let $X$ be a graph on $n$ vertices with adjacency matrix $A$, and let $U(t)=e^{itA}$ be its continuous-time quantum walk~\cite{FarhiGutmann98}. The mixing matrix of the walk is
\begin{equation}\label{eq:M}
 M(t)=U(t)\circ\overline{U(t)},\qquad M(t)_{jk}=|U(t)_{jk}|^2,
\end{equation}
where $\circ$ is the entrywise product. Every row of $M(t)$ is a probability distribution: $M(t)_{jk}$ is the probability of finding at vertex $k$ a walker that started at vertex $j$. Since $A$ is real and symmetric, $U(-t)=\overline{U(t)}$ and therefore $M(-t)=M(t)$. The sign convention in the exponent is immaterial, and nothing is lost by working with time distributions on $[0,\infty)$.

Godsil~\cite{Godsil13} studied the Ces\`aro limit of $\frac1T\int_0^T M(t)\,dt$ as $T\to\infty$, the \emph{average mixing matrix} (see also~\cite{CGGZ18}). Baptista, Coutinho and Marques~\cite{BCM24} replaced this uniform time average by an arbitrary Borel probability measure $\mu$ on $\R$, and considered
\begin{equation}\label{eq:Mhat}
 \Mhat[\mu]=\int_{\R}M(t)\,d\mu(t).
\end{equation}
We say that $X$ has \emph{uniform average mixing} (UAM) if some $\mu$ satisfies
\begin{equation}\label{eq:UAM}
 \Mhat[\mu]=\frac1n\,J,
\end{equation}
where $J$ is the all-ones matrix. In words: if the observation time is drawn from $\mu$, then from every starting vertex each vertex is reached with probability exactly $1/n$. This concerns averaged transition probabilities only; it does not say that the state of the walker is uniform at any particular instant. Baptista, Coutinho and Marques constructed such measures for $P_3$ and $P_4$. Kang~\cite{Kang26} has recently studied the question for all paths.

\subsection{Earlier results on paths}
Write $q=n+1$ for the path $P_n$ and let $\theta_r=2\cos(r\pi/q)$, $1\le r\le q-1$, be its eigenvalues. Kang works with the differences $\theta_r-\theta_s$, called \emph{Bohr frequencies}, and proves three things.
\begin{enumerate}
\item[(K1)] UAM holds on $P_{q-1}$ if $q$ is a power of two, a prime, or twice a prime. These are exactly the values of $q$ for which pretty good state transfer between the end vertices occurs~\cite{GKSS12}.
\item[(K2)] UAM fails on $P_{q-1}$ if $6\mid q$ with $q\ge12$, or $15\mid q$, or $21\mid q$. In these cases two Bohr frequencies coincide although UAM forces different coherence values on them: a \emph{parity collision} (Section~\ref{sec:finite}).
\item[(K3)] For every $q$, UAM on $P_{q-1}$ is equivalent to a convex-hull membership problem: an explicit target vector must lie in the (suitably closed) convex hull of the curve $t\mapsto(\cos((\theta_r-\theta_s)t))_{r<s}$.
\end{enumerate}
The first modulus outside (K1) and (K2) is $q=9$, that is, the path $P_8$. The next undecided moduli are $q=20,25,27,28,33,35,\dots$, and infinitely many remain open after Kang's results. Table~\ref{tab:prior} records how the work of this paper relates to the literature it uses.

\begin{table}[ht]
\centering
\caption{Earlier work and its role in this paper.}\label{tab:prior}
\small
\begin{tabular}{@{}p{0.30\textwidth}p{0.62\textwidth}@{}}
\toprule
Reference & Result used here\\
\midrule
Godsil~\cite{Godsil13}; Coutinho, Godsil, Guo, Zhan~\cite{CGGZ18} & Average mixing matrix of a continuous-time quantum walk and its spectral expansion.\\[3pt]
Godsil, Kirkland, Severini, Smith~\cite{GKSS12} & Pretty good state transfer between the end vertices of $P_{q-1}$ occurs exactly when $q$ is a prime, twice a prime, or a power of two.\\[3pt]
Baptista, Coutinho, Marques~\cite{BCM24} & Averaging against general time distributions; UAM on $P_3$ and $P_4$.\\[3pt]
Kang~\cite{Kang26} & Forced coherence values, parity collisions, and results (K1)--(K3).\\[3pt]
This paper & UAM on $P_8$ and sixteen further paths by explicit certificates; classification of UAM on $P_n$ for $n\le 63$; smooth sampling densities; failure of the phase ramp at $q=9$.\\
\bottomrule
\end{tabular}
\end{table}

\subsection{Results}
\begin{theorem}[The path $P_8$]\label{thm:P8}
$P_8$ has uniform average mixing. Explicitly, there are $17$ rational times $t_j=m_j/100$ and weights $w_j>0$ with $\sum_jw_j=1$ such that $\sum_jw_jM(t_j)=\tfrac18J$. The times and weights are listed in Appendix~\ref{app:P8}. The weights are the exact solution of a $17\times17$ linear system and are rigorously enclosed to more than $47$ decimal places.
\end{theorem}

\begin{theorem}[Further paths]\label{thm:more}
For each $q\in\{20,\allowbreak\ 25,\allowbreak\ 27,\allowbreak\ 28,\allowbreak\ 33,\allowbreak\ 35,\allowbreak\ 39,\allowbreak\ 40,\allowbreak\ 44,\allowbreak\ 49,\allowbreak\ 50,\allowbreak\ 51,\allowbreak\ 52,\allowbreak\ 55,\allowbreak\ 56,\allowbreak\ 57\}$ the path $P_{q-1}$ has uniform average mixing, realised by a probability measure on exactly $\lfloor (q-1)^2/4\rfloor+1$ rational times $t_j=m_j/100$. The times are in the ancillary files, and Table~\ref{tab:results} summarises the certificates.
\end{theorem}

\begin{corollary}[Classification for $n\le 63$]\label{cor:class}
Let $2\le n\le 63$ and $q=n+1$. Then $P_n$ has uniform average mixing if and only if $15\nmid q$, $21\nmid q$, and it is not the case that $6\mid q$ with $q\ge12$. Equivalently, UAM holds if and only if no parity collision occurs.
\end{corollary}

\begin{figure}[ht]
\centering
\includegraphics[width=0.97\textwidth]{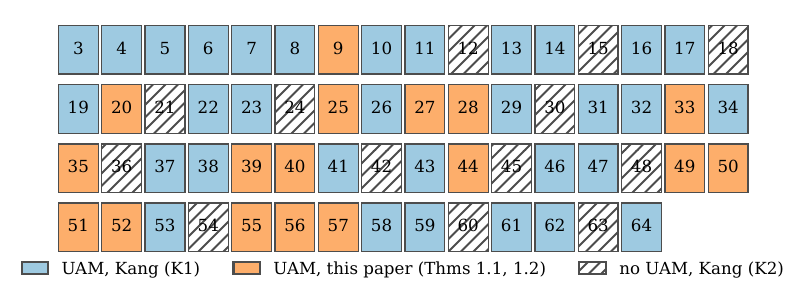}
\caption{Status of every modulus $3\le q\le 64$ (path $P_{q-1}$). Blue: UAM by Kang's theorem (K1). Orange: UAM by Theorems~\ref{thm:P8} and~\ref{thm:more}. Hatched: no UAM by Kang's theorem (K2). The basis for each $q$ is listed in Appendix~\ref{app:status}.}\label{fig:status}
\end{figure}

\begin{proposition}[The phase ramp fails at $q=9$]\label{prop:ramp}
For $q=9$ one has $\theta_1=\theta_2+\theta_4$. Hence every phase vector $(t\theta_1,\dots,t\theta_4)\bmod 2\pi$, and every limit of such vectors, satisfies $\vartheta_1\equiv\vartheta_2+\vartheta_4$, whereas the ramp $\vartheta_r(\xi)=(\tfrac q2-r)\xi$ violates this relation for every $\xi\not\equiv0\pmod{4\pi}$.
\end{proposition}

\begin{conjecture}\label{conj:main}
For every $q\ge3$, the path $P_{q-1}$ has uniform average mixing if and only if no parity collision occurs among its Bohr frequencies.
\end{conjecture}

\subsection{What is and is not established}
Theorems~\ref{thm:P8} and~\ref{thm:more} are finite statements, each resting on an explicit certificate. Corollary~\ref{cor:class} is a finite classification that combines three ingredients: Kang's positive theorem~(K1), Kang's obstruction~(K2), and the new certificates. None of the three suffices alone. We do \emph{not} prove that UAM holds for every collision-free $q$; that is Conjecture~\ref{conj:main}, which the finite range $q\le 64$ supports but does not settle.

Sections~\ref{sec:reduction} and~\ref{sec:finite} set up the spectral reduction and prove the sufficiency half of the coherence criterion, which is all the certificates need. The reduction, the fact that the coherence values are forced, and the parity-collision obstruction are due to Kang~\cite{Kang26}, who builds on~\cite{BCM24,Godsil13,CGGZ18}. The new results are Theorems~\ref{thm:P8} and~\ref{thm:more}, Corollary~\ref{cor:class}, Proposition~\ref{prop:ramp}, and Proposition~\ref{prop:smooth}, together with the computations supporting them. The certificates establish existence only, and every non-existence statement is Kang's. At the time of writing~\cite{Kang26} is an arXiv preprint that has not been refereed. Theorems~\ref{thm:P8} and~\ref{thm:more} do not depend on it, because they use only the sufficiency direction proved in Section~\ref{sec:reduction}; Corollary~\ref{cor:class} depends on it through~(K2).

\section{Spectral reduction}\label{sec:reduction}

Fix $q\ge3$ and put $N=q-1$. The path $P_N$ has eigenvalues and orthonormal eigenvectors
\[
 \theta_r=2\cos\frac{r\pi}{q},\qquad v_r(k)=\sqrt{\tfrac2q}\,\sin\frac{rk\pi}{q},\qquad 1\le r,k\le N.
\]
Put $E_r=v_rv_r^{\mathsf T}$, so that $U(t)=\sum_r e^{it\theta_r}E_r$. Let $R$ be the reversal matrix, $R_{kl}=\delta_{k+l,q}$, and let $J$ be the all-ones matrix. For a probability measure $\mu$ on $\R$ define the \emph{coherences}
\begin{equation}\label{eq:coherence}
 y_{rs}(\mu)=\int_\R \cos\bigl((\theta_r-\theta_s)t\bigr)\,d\mu(t).
\end{equation}

\begin{lemma}[Spectral expansion]\label{lem:expansion}
$M(t)=\sum_{r,s}\cos\bigl((\theta_r-\theta_s)t\bigr)\,E_r\circ E_s$. Consequently
\[
 \Mhat[\mu]=D_0+2\sum_{r<s}y_{rs}(\mu)\,E_r\circ E_s,\qquad D_0=\sum_rE_r\circ E_r.
\]
\end{lemma}
\begin{proof}
Entrywise, $U(t)_{kl}\overline{U(t)_{kl}}=\sum_{r,s}e^{it(\theta_r-\theta_s)}E_r(k,l)E_s(k,l)$. Swapping $r$ and $s$ conjugates the phase and leaves $E_r\circ E_s$ unchanged, so the sum is real and equals the cosine sum. Integrate, and use $y_{rr}=1$ and $y_{rs}=y_{sr}$.
\end{proof}

\begin{remark}[Conventions]
Lemma~\ref{lem:expansion} shows that $M(t)$ depends on $t$ only through the cosines $\cos((\theta_r-\theta_s)t)$. Consequently $\Mhat[\mu]$ depends on $\mu$ only through the cosine moments~\eqref{eq:coherence}; no symmetry of $\mu$ is required, and the sine moments never enter. Replacing $U(t)$ by $e^{-itA}$ reflects $t\mapsto-t$ and changes nothing.
\end{remark}

\begin{lemma}[Reflection symmetry]\label{lem:reflect}
(a) $\theta_{q-r}=-\theta_r$. (b) $v_{q-r}(k)=(-1)^{k+1}v_r(k)$; therefore $E_{q-r}(k,l)=(-1)^{k+l}E_r(k,l)$ and $Rv_r=(-1)^{r+1}v_r$. (c) $E_{q-s}\circ E_{q-r}=E_r\circ E_s$ and $\theta_{q-s}-\theta_{q-r}=\theta_r-\theta_s$, so $y_{q-s,q-r}=y_{rs}$.
\end{lemma}
\begin{proof}
Part (a) and the formula for $v_{q-r}$ follow from $\cos(\pi-x)=-\cos x$ and $\sin(k\pi-x)=(-1)^{k+1}\sin x$. Likewise $(Rv_r)(k)=v_r(q-k)=(-1)^{r+1}v_r(k)$. For (c), the signs $(-1)^{k+l}$ cancel in the entrywise product.
\end{proof}

\begin{lemma}[Three identities]\label{lem:ids}
(a) $\sum_{r,s}E_r\circ E_s=I$ and $\sum_{r,s}(-1)^{r+s}E_r\circ E_s=R$.
(b) $D_0+2\sum_{r<s,\ s-r\ \mathrm{even}}E_r\circ E_s=\tfrac12(I+R)$.
(c) $D_0=\dfrac{1}{2q}\,(2J+I+R)$.
\end{lemma}
\begin{proof}
(a) Since $\sum_rE_r=I$, we get $\sum_{r,s}E_r\circ E_s=I\circ I=I$. By Lemma~\ref{lem:reflect}(b), $R=R\sum_rE_r=\sum_r(-1)^{r+1}E_r$, hence $\sum_r(-1)^rE_r=-R$ and $\sum_{r,s}(-1)^{r+s}E_r\circ E_s=R\circ R=R$.
(b) Adding the two identities in (a) cancels the terms with $r+s$ odd and doubles those with $r+s$ even, so $2\sum_{r+s\ \mathrm{even}}E_r\circ E_s=I+R$. Splitting off the diagonal terms and pairing $(r,s)$ with $(s,r)$ gives the claim.
(c) $D_0(k,l)=\frac4{q^2}\sum_{r=1}^{q-1}\sin^2\frac{rk\pi}q\sin^2\frac{rl\pi}q$. Expand $\sin^2x\sin^2y=\frac14(1-\cos2x)(1-\cos2y)$ and use $\sum_{r=1}^{q-1}\cos\frac{2\pi rm}{q}=q\,[q\mid m]-1$ for integers $m$. This gives $\sum_{r}\sin^2\sin^2=\frac q8\,(2+\delta_{k,l}+\delta_{k+l,q})$ for $1\le k,l\le q-1$, and therefore $D_0(k,l)=\frac{1}{2q}(2+\delta_{k,l}+\delta_{k+l,q})$.
\end{proof}

\begin{proposition}[Sufficient coherence values]\label{prop:suff}
Let $\mu$ be a probability measure on $\R$ such that for all $1\le r<s\le N$
\begin{equation}\label{eq:target}
 y_{rs}(\mu)=\begin{cases}-1/N, & s-r \text{ even},\\ \ \ 0, & s-r\text{ odd}.\end{cases}
\end{equation}
Then $\Mhat[\mu]=\frac1N J$.
\end{proposition}
\begin{proof}
Let $\Sigma$ be the sum of $E_r\circ E_s$ over all $r<s$ with $s-r$ even. By Lemma~\ref{lem:expansion} and~\eqref{eq:target}, $\Mhat[\mu]=D_0-\tfrac2N\Sigma$, and Lemma~\ref{lem:ids}(b) gives $2\Sigma=\tfrac12(I+R)-D_0$. Hence
\[
 \Mhat[\mu]=\Bigl(1+\frac1N\Bigr)D_0-\frac{I+R}{2N}=\frac{q}{N}\cdot\frac{2J+I+R}{2q}-\frac{I+R}{2N}=\frac1N J,
\]
by Lemma~\ref{lem:ids}(c) and $1+1/N=q/N$.
\end{proof}

\begin{remark}[Sufficiency, necessity, equivalence]\label{rem:nec}
Proposition~\ref{prop:suff} is a \emph{sufficient} condition for UAM, and it is the only direction needed for every existence result in this paper. The converse, that~\eqref{eq:target} is also \emph{necessary}, is due to Kang~\cite{Kang26}: any measure with $\Mhat[\mu]=\frac1NJ$ has exactly these coherence values. The two directions together give the equivalence behind~(K3). We use the converse only for the non-existence statements in Corollary~\ref{cor:class} and Proposition~\ref{prop:obstruction}.
\end{remark}

\section{Frequency classes and finite certificates}\label{sec:finite}

\subsection{Parity collisions}
For $1\le r<s\le N$ put $\Delta_{rs}=\theta_r-\theta_s>0$. Lemma~\ref{lem:reflect}(c) gives $\Delta_{rs}=\Delta_{q-s,q-r}$, but further coincidences among the $\Delta_{rs}$ may occur. Let $\mathcal F_q=\{\varphi_1,\dots,\varphi_R\}$ be the set of \emph{distinct} values of the $\Delta_{rs}$.

\begin{definition}
$q$ has a \emph{parity collision} if some $\varphi\in\mathcal F_q$ equals both $\Delta_{rs}$ and $\Delta_{r's'}$ for two pairs with $s-r\not\equiv s'-r'\pmod 2$.
\end{definition}

\begin{example}\label{ex:collision}
Let $q=12$. Then $\theta_1=\tfrac{\sqrt6+\sqrt2}{2}$, $\theta_3=\sqrt2$, $\theta_5=\tfrac{\sqrt6-\sqrt2}{2}$ and $\theta_6=0$, so
\[
 \theta_1-\theta_3=\theta_5-\theta_6=\frac{\sqrt6-\sqrt2}{2}.
\]
The pairs $(1,3)$ and $(5,6)$ share one Bohr frequency, yet $s-r$ is even for the first and odd for the second. Condition~\eqref{eq:target} would force $y_{13}=-1/11$ and $y_{56}=0$, although both equal $\int\cos\bigl(\tfrac{\sqrt6-\sqrt2}{2}\,t\bigr)\,d\mu(t)$. No measure can satisfy both. This is the smallest modulus with a parity collision.
\end{example}

\begin{proposition}[Obstruction; Kang]\label{prop:obstruction}
If $q$ has a parity collision, then $P_{q-1}$ has no uniform average mixing.
\end{proposition}
\begin{proof}
Suppose $\mu$ gives $\Mhat[\mu]=\frac1NJ$. By the converse in Remark~\ref{rem:nec}, $\mu$ satisfies~\eqref{eq:target}. At a collision, two pairs with different prescribed values $-1/N$ and $0$ have the same Bohr frequency, so their coherences~\eqref{eq:coherence} are the same number. This is a contradiction.
\end{proof}

If $q$ has no parity collision, each $\varphi_i$ carries a well-defined target $c_i\in\{-1/N,0\}$, determined by the parity of $s-r$ for any pair with $\Delta_{rs}=\varphi_i$, and~\eqref{eq:target} is equivalent to the $R$ equations
\begin{equation}\label{eq:moments}
 \int_\R\cos(\varphi_it)\,d\mu(t)=c_i,\qquad i=1,\dots,R.
\end{equation}

\begin{remark}[Exact frequency classes]\label{rem:exact}
The set $\mathcal F_q$ was computed exactly rather than numerically. With $\zeta=e^{i\pi/q}$ one has $\theta_r-\theta_s=\zeta^r+\zeta^{-r}-\zeta^s-\zeta^{-s}$, and two such numbers are equal if and only if their images in $\Z[x]/(\Phi_{2q}(x))$ agree, where $\Phi_{2q}$ is the cyclotomic polynomial. For every $3\le q\le200$ this computation shows two things. First, $q$ has a parity collision exactly when $6\mid q$ with $q\ge12$, or $15\mid q$, or $21\mid q$, in agreement with~(K2). Second, for each of the $155$ collision-free moduli in this range, $R=\lfloor N^2/4\rfloor$; that is, the only coincidences among the $\Delta_{rs}$ are those forced by Lemma~\ref{lem:reflect}(c).
\end{remark}

\subsection{Finite certificates}
\begin{proposition}[Finite certificates]\label{prop:finite}
Let $q$ have no parity collision. Let $t_1,\dots,t_K\in\R$, let $B\in\R^{(R+1)\times K}$ have entries $B_{ij}=\cos(\varphi_it_j)$ for $i\le R$ and $B_{R+1,j}=1$, and put $b=(c_1,\dots,c_R,1)^{\mathsf T}$. If $w\in\R^K$ satisfies $Bw=b$ with every $w_j>0$, then $\mu=\sum_jw_j\delta_{t_j}$ is a probability measure with $\Mhat[\mu]=\frac1NJ$.
\end{proposition}
\begin{proof}
The last row of $Bw=b$ states $\sum_jw_j=1$, and the other rows state~\eqref{eq:moments}. Apply Proposition~\ref{prop:suff}.
\end{proof}

When $K=R+1$ and $B$ is nonsingular, $w=B^{-1}b$ is the only solution, and ``all $w_j>0$'' becomes a statement about one explicit linear system. What has to be proved is therefore exactly two facts: $\det B\ne0$, and $B^{-1}b>0$ componentwise. A numerical solver returning positive weights proves neither; interval arithmetic can (Section~\ref{sec:computation}).

\subsection{The convex-geometric form}
Define $v(t)=(\cos(\varphi_1t),\dots,\cos(\varphi_Rt))^{\mathsf T}\in\R^R$ and $c=(c_1,\dots,c_R)^{\mathsf T}$. Equation~\eqref{eq:moments} says $\int v\,d\mu=c$.

\begin{proposition}\label{prop:convex}
Let $q$ have no parity collision. There is a probability measure $\mu$ with $\int v\,d\mu=c$ if and only if $c\in\conv\{v(t):t\in\R\}$. In that case $\mu$ can be taken finitely supported with at most $R+1$ atoms.
\end{proposition}
\begin{proof}
A finite convex combination of points $v(t_j)$ is $\int v\,d\mu$ for the corresponding atomic measure. Conversely, the barycentre of a probability measure on a subset of $\R^R$ lies in the convex hull of that subset (a standard fact), so $c\in\conv\{v(t)\}$. Finally, Carath\'eodory's theorem writes any point of the hull as a convex combination of at most $R+1$ points of the set.
\end{proof}

This explains why the certificates below have $K=R+1$ atoms: no more are ever needed. It also shows that the question is one of membership in the convex hull itself. The \emph{closed} convex hull can be strictly larger, so the closed-hull formulation (K3) and the existence of a measure are not literally the same statement, and our certificates do not use closure: each exhibits $c$ as an explicit finite convex combination of points of the curve.

\subsection{Smooth sampling densities}
\begin{proposition}[Smooth sampling densities]\label{prop:smooth}
Suppose $t_1,\dots,t_K>0$, $K=R+1$, $B$ is nonsingular and $w=B^{-1}b>0$. Then there is a nonnegative $C^\infty$ probability density $f$, compactly supported in $(0,\infty)$, with $\int M(t)f(t)\,dt=\frac1NJ$.
\end{proposition}
\begin{proof}
Fix an even, nonnegative $\rho\in C_c^\infty(\R)$ with $\int\rho=1$, and put $\rho_\varepsilon(s)=\varepsilon^{-1}\rho(s/\varepsilon)$ and $\hat\rho(\lambda)=\int\cos(\lambda s)\rho(s)\,ds$.

\emph{Smoothing alone changes the moments.} Replacing each atom $\delta_{t_j}$ by the bump $\rho_\varepsilon(\cdot-t_j)$ multiplies the $i$-th cosine moment of that atom by $\hat\rho(\varepsilon\varphi_i)$: since $\rho$ is even, $\int\cos(\varphi(t_j+s))\rho_\varepsilon(s)\,ds=\hat\rho(\varepsilon\varphi)\cos(\varphi t_j)$. As $\hat\rho(\varepsilon\varphi_i)<1$ in general, the smoothed measure with the old weights $w$ misses the targets $c_i$. A correction of the weights is needed.

\emph{Correcting the weights.} For small $\varepsilon$ all $\hat\rho(\varepsilon\varphi_i)$ are positive, because $\hat\rho(\varepsilon\varphi)\to1$ as $\varepsilon\to0$. Define $b^\varepsilon_i=c_i/\hat\rho(\varepsilon\varphi_i)$ for $i\le R$ and $b^\varepsilon_{R+1}=1$, and let $w^\varepsilon=B^{-1}b^\varepsilon$. The right-hand side $b^\varepsilon$ tends to $b$ and $B$ is fixed and invertible, so $w^\varepsilon\to w$. Since every $w_j>0$, also $w^\varepsilon_j>0$ for all small $\varepsilon$, and the last row of $Bw^\varepsilon=b^\varepsilon$ gives $\sum_jw^\varepsilon_j=1$.

\emph{The density.} Let $f_\varepsilon(t)=\sum_jw^\varepsilon_j\rho_\varepsilon(t-t_j)$. It is smooth and nonnegative, it has total mass $\sum_jw^\varepsilon_j=1$, and it is supported in $\bigcup_j[t_j-\varepsilon,t_j+\varepsilon]\subset(0,\infty)$ for small $\varepsilon$, because all $t_j>0$. Its moments are
\[
 \int\cos(\varphi_it)f_\varepsilon(t)\,dt=\hat\rho(\varepsilon\varphi_i)\,(Bw^\varepsilon)_i=\hat\rho(\varepsilon\varphi_i)\,b^\varepsilon_i=c_i,
\]
so Proposition~\ref{prop:suff} applies.
\end{proof}
The argument is existential; it does not give an explicit value of $\varepsilon$.

\section{The path \texorpdfstring{$P_8$}{P8}}\label{sec:P8}

\subsection{The sixteen frequency classes}
\begin{figure}[ht]
\centering
\includegraphics[width=0.62\textwidth]{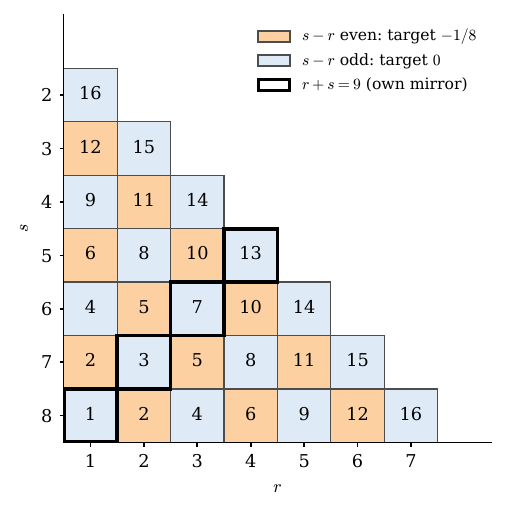}
\caption{The $28$ pairs $r<s$ for $q=9$. Each cell is labelled by its frequency class $1,\dots,16$ (numbered as in Table~\ref{tab:classes9}); a pair and its mirror $(9-s,9-r)$ carry the same label. Shading shows the parity of $s-r$, which the mirror preserves.}\label{fig:classes}
\end{figure}

Take $q=9$ and $N=8$. Among the $28$ pairs $r<s$, the reflection $(r,s)\mapsto(9-s,9-r)$ fixes the four pairs with $r+s=9$ and exchanges the remaining $24$ in twelve couples, which gives $4+12=16$ classes. Figure~\ref{fig:classes} shows the pairs and Table~\ref{tab:classes9} lists the classes with a representative $(r,s)$ satisfying $r+s\le9$, its mirror, the Bohr frequency, and the prescribed coherence $c_i$.

\begin{table}[ht]
\centering
\caption{The $16$ frequency classes for $q=9$, ordered by decreasing frequency. Each class has a representative $(r,s)$ with $r+s\le9$ and a mirror pair $(9-s,9-r)$; the four classes with $r+s=9$ are their own mirrors. $c_i$ is the coherence prescribed by~\eqref{eq:target}.}\label{tab:classes9}
\small
\begin{tabular}{@{}cccccc@{}}
\toprule
$i$ & representative $(r,s)$ & mirror $(9-s,9-r)$ & $\Delta_{rs}=\theta_r-\theta_s$ & $s-r$ & $c_i$\\
\midrule
1 & $(1,8)$ & own mirror & $3.758770$ & odd & $0$ \\
2 & $(1,7)$ & $(2,8)$ & $3.411474$ & even & $-1/8$ \\
3 & $(2,7)$ & own mirror & $3.064178$ & odd & $0$ \\
4 & $(1,6)$ & $(3,8)$ & $2.879385$ & odd & $0$ \\
5 & $(2,6)$ & $(3,7)$ & $2.532089$ & even & $-1/8$ \\
6 & $(1,5)$ & $(4,8)$ & $2.226682$ & even & $-1/8$ \\
7 & $(3,6)$ & own mirror & $2.000000$ & odd & $0$ \\
8 & $(2,5)$ & $(4,7)$ & $1.879385$ & odd & $0$ \\
9 & $(1,4)$ & $(5,8)$ & $1.532089$ & odd & $0$ \\
10 & $(3,5)$ & $(4,6)$ & $1.347296$ & even & $-1/8$ \\
11 & $(2,4)$ & $(5,7)$ & $1.184793$ & even & $-1/8$ \\
12 & $(1,3)$ & $(6,8)$ & $0.879385$ & even & $-1/8$ \\
13 & $(4,5)$ & own mirror & $0.694593$ & odd & $0$ \\
14 & $(3,4)$ & $(5,6)$ & $0.652704$ & odd & $0$ \\
15 & $(2,3)$ & $(6,7)$ & $0.532089$ & odd & $0$ \\
16 & $(1,2)$ & $(7,8)$ & $0.347296$ & odd & $0$ \\
\bottomrule
\end{tabular}
\end{table}

Every pair lies in exactly one class, either as a representative or as its mirror. The mirror preserves $s-r$, so the parity is constant on each class and no parity collision occurs. The sixteen frequencies are pairwise distinct: any two differ by at least $0.04$, which can be read off from the six-decimal values in Table~\ref{tab:classes9}, and distinctness is also confirmed by the exact computation of Remark~\ref{rem:exact}. Hence $\mathcal F_9$ has exactly $R=16$ elements.

\subsection{The linear system and the proof of Theorem~\ref{thm:P8}}
Let $\varphi_1,\dots,\varphi_{16}$ be the frequencies of Table~\ref{tab:classes9}, let $t_j=m_j/100$ for the seventeen integers $m_j$ in Appendix~\ref{app:P8}, and let $B\in\R^{17\times17}$ and $b\in\R^{17}$ be
\[
 B_{ij}=\cos(\varphi_it_j)\ (1\le i\le16),\qquad B_{17,j}=1,\qquad b_i=c_i\ (1\le i\le16),\qquad b_{17}=1,
\]
where $c_i=-\tfrac18$ if $s-r$ is even and $c_i=0$ if it is odd.

\begin{proof}[Proof of Theorem~\ref{thm:P8}]
By Proposition~\ref{prop:finite} it suffices to show that $B$ is nonsingular and $B^{-1}b>0$. Both facts were established by interval arithmetic in three independent implementations (Section~\ref{sec:computation}); Table~\ref{tab:quant} lists the certified quantities. Nonsingularity follows because every pivot of the interval Gaussian elimination excludes zero, and positivity because every weight enclosure has a strictly positive lower endpoint, the smallest being at least $0.02457921792546155411$. The weights are \emph{defined} by $w=B^{-1}b$; the decimals in Appendix~\ref{app:P8} only display them.
\end{proof}

\begin{figure}[ht]
\centering
\includegraphics[width=0.78\textwidth]{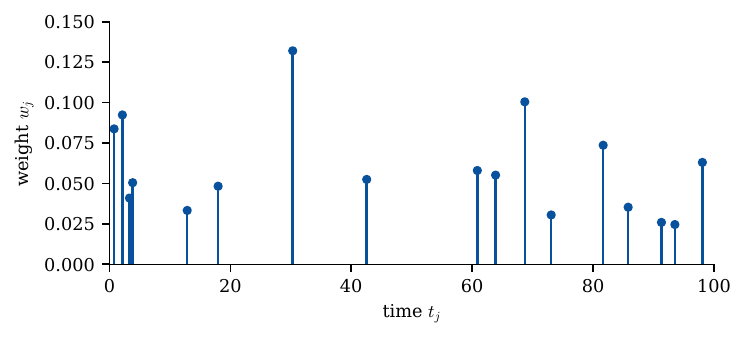}
\caption{The certified measure for $P_8$: seventeen times in $[0,100]$ and their weights.}\label{fig:p8}
\end{figure}

\section{Why \texorpdfstring{$P_8$}{P8} needs a new argument}\label{sec:ramp}

A phase vector $(t\theta_1,\dots,t\theta_N)\bmod2\pi$ arising from a time $t$ lies in the closure $\mathbb T_q$ of the line $\{t\,(\theta_r)_r\}$ in the torus. By Kronecker's theorem, $\mathbb T_q$ is the subtorus cut out by all integer linear relations among the $\theta_r$. If $\theta_1,\dots,\theta_m$ with $m=\lfloor(q-1)/2\rfloor$ are linearly independent over $\Q$, the line is dense in the full $m$-torus, so every phase pattern compatible with the trivial symmetry $\theta_{q-r}=-\theta_r$ can be approximated by actual times. If there is a rational relation among them, the orbit stays inside the proper subtorus on which that relation holds, and only phase patterns obeying it can occur.

A natural family for building a measure with the required coherences is the one-parameter ramp $\vartheta_r(\xi)=(\tfrac q2-r)\xi$, whose value at $\xi=\pi$ is the phase pattern of end-to-end state transfer. It respects the trivial symmetry, so it lies in $\mathbb T_q$ whenever the positive eigenvalues are rationally independent. An exact computation confirms this independence for every $q\le120$ in family~(K1). At $q=9$ it fails: the four positive eigenvalues span a $\Q$-space of dimension only three.

\begin{proof}[Proof of Proposition~\ref{prop:ramp}]
$\cos\frac{2\pi}9+\cos\frac{4\pi}9=2\cos\frac\pi3\cos\frac\pi9=\cos\frac\pi9$, that is, $\theta_1=\theta_2+\theta_4$. Hence $t\theta_1\equiv t\theta_2+t\theta_4$ for every $t$. This condition is closed, so it holds on all of $\mathbb T_9$. On the ramp, $\vartheta_1-\vartheta_2-\vartheta_4=(\tfrac72-\tfrac52-\tfrac12)\xi=\xi/2$, which is not $0\pmod{2\pi}$ unless $\xi\equiv0\pmod{4\pi}$.
\end{proof}

An exact computation in $\Z[x]/\Phi_{18}(x)$ shows that $\theta_1,\dots,\theta_4$ span a $\Q$-space of dimension $3$ and that this relation generates all relations among them. What Proposition~\ref{prop:ramp} establishes is the failure of one particular construction, measures carried by the ramp. It does not say that no construction exists, and Theorem~\ref{thm:P8} supplies one: the target must be realised on the three-dimensional torus $\mathbb T_9$ in some other way.

\section{Computer-assisted resolution of further moduli}\label{sec:computation}

\subsection{Locating the times}
By Proposition~\ref{prop:finite} we need $R+1$ times and positive weights solving $Bw=b$. We looked for them with a finite-grid phase-I linear program solved by column generation. Candidate times are the points of a finite uniform grid in $(0,T]$, with mesh $1/100$ for $q\le28$ and $1/50$ for larger $q$, and $T$ between $100$ and $30000$ depending on $q$. The search starts from about $2R$ random grid points and solves the linear program that minimises the $\ell^1$ violation of $\sum_jw_j\cos(\varphi_it_j)=c_i$, $\sum_jw_j=1$, $w\ge0$. The dual solution then prices every grid point: a point whose reduced cost is negative, that is, a maximiser of the trigonometric polynomial $\pi_0+\sum_i\pi_i\cos(\varphi_it)$ with positive value, is added as a new column, and the program is solved again. The loop stops when the phase-I violation falls below $10^{-11}$. This threshold supplies a candidate support only: because the search uses double precision, it does not prove exact feasibility. A vertex solution of the final program has exactly $R+1$ positive weights, and the grid points carrying them are the candidate times. The exact feasibility and positivity claims are established independently by the interval certificates below. The programs were solved with HiGHS~\cite{HiGHS} through SciPy~\cite{SciPy} in double precision; see~\cite{HK93} for background on such exchange methods.

Because the times are grid points, they are exact rationals $m_j/100$ (or $m_j/50$), and no rounding enters between the search and the verification. This search plays no role in the proof. Its only output is a list of times, and everything else is verified from scratch as described below. A failed search proves nothing: with too short a window, for example $T=400$ at $q=25$, the program reports infeasibility although a certificate exists, and \emph{failure of the search never implies that no UAM measure exists}. All seventeen undecided moduli $q\le64$ were searched and all produced certificates. Moduli $q\ge65$ were not searched.

\subsection{What the verification proves}
Each certificate rests on interval arithmetic: every real number that enters is replaced by an interval guaranteed to contain it, and every operation returns an interval guaranteed to contain the true result. If interval Gaussian elimination runs to completion with no pivot interval containing zero, then every real matrix inside the interval matrix is nonsingular, and the computed intervals contain the corresponding solutions~\cite{Neumaier90}. Since $B$ lies inside the interval matrix built from enclosures of its entries, $B$ is nonsingular and $B^{-1}b$ lies in the computed enclosure; if all lower endpoints are positive, then $B^{-1}b>0$. That is exactly what Proposition~\ref{prop:finite} requires. Three implementations were used for $q=9$.

\emph{(i) Standard library.} The program uses only Python integers. A real number is stored as an interval $[a/S,\,b/S]$ with integer endpoints and $S=10^{60}$, and every operation rounds the lower endpoint down and the upper endpoint up by floor and ceiling division, so the true value is never lost. The number $\pi$ is enclosed by Machin's formula $16\arctan\frac15-4\arctan\frac1{239}$, each arctangent by its alternating series with the first omitted term as the bound on the tail. Cosines are evaluated after reduction modulo $2\pi$ to $[-\pi,\pi]$, by the Taylor polynomial of degree $120$; since $|y|\le\pi<3.142$, the terms of the series decrease from the first omitted one on, and $|y|^{122}/122!$ bounds the remainder. The Gaussian elimination picks pivots of largest midpoint modulus and asserts that no pivot interval contains zero; a final assertion checks that every weight has a positive lower endpoint.

\emph{(ii) Arb.} Python-flint~\cite{FLINT} exposes Arb's midpoint--radius ball arithmetic~\cite{Johansson17}, in which every operation propagates a rigorous radius that also absorbs rounding. We used $1024$ bits. The routine \texttt{arb\_mat\_solve} certifies nonsingularity and returns balls containing the solution, or fails; positivity of a ball is tested by Arb's comparison, which is true only if the whole ball is positive.

\emph{(iii) mpmath.} The module \texttt{mpmath.iv}~\cite{mpmath} is an independent interval implementation with outward-rounded endpoints. We used $80$ digits and its interval LU solver.

\emph{Direct check.} As a consistency check that avoids Lemmas~\ref{lem:expansion}--\ref{lem:ids} and the target values altogether, we computed $\sum_jw_j\,|e^{it_jA}|^{\circ2}$ from Arb's rigorous matrix exponential, which uses Taylor series with scaling and squaring and a rigorous truncation bound. Each entry of $U(t_j)$ is obtained as a ball, its squared modulus is formed, the certified weights are applied, and the result is compared with $1/N$. For $q=9$ every entry deviates from $1/8$ by less than $4\times10^{-300}$; for each other certified case with $q\le28$ the deviation is below $3\times10^{-269}$. This check supports the theorem but is not part of its proof, which rests on Proposition~\ref{prop:finite} and the positivity certificate.

\begin{table}[ht]
\centering
\caption{Certified quantities for $P_8$.}\label{tab:quant}
\small
\begin{tabular}{@{}p{0.43\textwidth}p{0.49\textwidth}@{}}
\toprule
Quantity & Certified result\\
\midrule
Matrix $B$ & $17\times17$, nonsingular\\
Pivots of the elimination & all $17$ enclosures exclude $0$; smallest modulus at least $0.82$ (standard library)\\
Weight enclosures & all $17$ have strictly positive lower endpoint in each implementation\\
Smallest weight & at least $0.02457921792546155411$ (standard library)\\
Widest weight enclosure & $3.3\times10^{-48}$ (standard library); $7.1\times10^{-73}$ (mpmath, $80$ digits); $6.6\times10^{-300}$ (Arb radius, $1024$ bits)\\
Agreement of the implementations & midpoints of the three enclosures agree to at least 57 decimal places for all $17$ weights\\
Direct matrix-exponential check & $\max|\sum_jw_jM(t_j)-\tfrac18J|<$ $4\times10^{-300}$\\
\bottomrule
\end{tabular}
\end{table}

\subsection{Further moduli}
\begin{figure}[ht]
\centering
\includegraphics[width=0.97\textwidth]{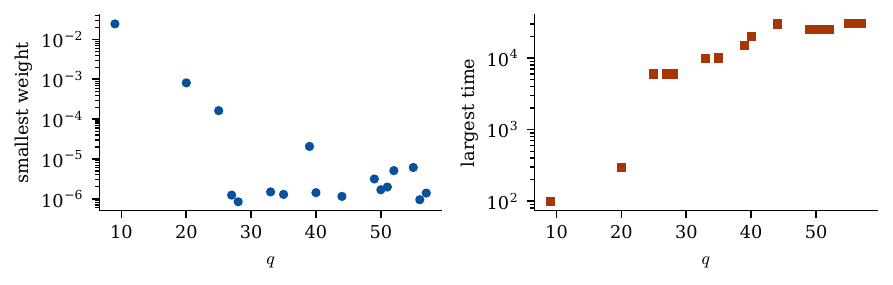}
\caption{Smallest certified weight (left) and largest time (right) for the certified moduli. Both reflect the search procedure rather than any intrinsic scale of the problem; see the discussion in Section~\ref{sec:discussion}.}\label{fig:scales}
\end{figure}

For every other undecided modulus up to $64$ the certificate was produced by the Arb routine of (ii), which is general in $q$; Table~\ref{tab:results} lists the outcome, and the certificate for $q=20$ was reproduced with \texttt{mpmath.iv} as well. The quantity $R=\lfloor N^2/4\rfloor$ is the number of frequency classes in every case. Figure~\ref{fig:scales} shows how the smallest weight and the largest time behave with $q$.

\begin{proof}[Proof of Theorem~\ref{thm:more}]
For each listed $q$ there is no parity collision, $R=\lfloor N^2/4\rfloor$, and $K=R+1$ times were produced. The certificate shows that $B$ is nonsingular and $B^{-1}b>0$ (Table~\ref{tab:results}). Proposition~\ref{prop:finite} applies.
\end{proof}

\begin{table}[ht]
\centering
\caption{Certified cases. $R$ is the number of distinct Bohr frequencies and $K=R+1$ the number of times; $t_{\max}$ is the largest time. The last two columns give a certified lower bound for the smallest weight and the largest radius of a weight enclosure (Arb, $1024$ bits). In every row $B$ is certified nonsingular and all weights are certified positive. Row $q=9$ is the case of Theorem~\ref{thm:P8}.}\label{tab:results}
\small
\begin{tabular}{@{}rrrrrll@{}}
\toprule
$q$ & $n=q-1$ & $R$ & $K$ & $t_{\max}$ & smallest weight $\ge$ & max.\ radius\\
\midrule
9 & 8 & 16 & 17 & 98.1 & $2.45\times10^{-2}$ & $6.5\times10^{-300}$ \\
20 & 19 & 90 & 91 & 298.5 & $8.14\times10^{-4}$ & $5.8\times10^{-269}$ \\
25 & 24 & 144 & 145 & 5983.3 & $1.63\times10^{-4}$ & $3.1\times10^{-303}$ \\
27 & 26 & 169 & 170 & 5983.3 & $1.24\times10^{-6}$ & $6.3\times10^{-303}$ \\
28 & 27 & 182 & 183 & 5983.3 & $8.44\times10^{-7}$ & $7.6\times10^{-303}$ \\
33 & 32 & 256 & 257 & 9972.1 & $1.49\times10^{-6}$ & $1.4\times10^{-302}$ \\
35 & 34 & 289 & 290 & 9993.7 & $1.29\times10^{-6}$ & $1.1\times10^{-302}$ \\
39 & 38 & 361 & 362 & 14910.4 & $2.07\times10^{-5}$ & $2.3\times10^{-302}$ \\
40 & 39 & 380 & 381 & 19987.2 & $1.43\times10^{-6}$ & $2.2\times10^{-302}$ \\
44 & 43 & 462 & 463 & 29910.3 & $1.15\times10^{-6}$ & $6.2\times10^{-302}$ \\
49 & 48 & 576 & 577 & 24987.5 & $3.15\times10^{-6}$ & $4.1\times10^{-302}$ \\
50 & 49 & 600 & 601 & 24925.3 & $1.69\times10^{-6}$ & $4.1\times10^{-302}$ \\
51 & 50 & 625 & 626 & 24987.5 & $1.97\times10^{-6}$ & $7.7\times10^{-302}$ \\
52 & 51 & 650 & 651 & 24925.3 & $5.10\times10^{-6}$ & $7.8\times10^{-302}$ \\
55 & 54 & 729 & 730 & 29985.0 & $6.12\times10^{-6}$ & $3.4\times10^{-302}$ \\
56 & 55 & 756 & 757 & 29985.0 & $9.50\times10^{-7}$ & $5.6\times10^{-302}$ \\
57 & 56 & 784 & 785 & 29985.0 & $1.39\times10^{-6}$ & $5.3\times10^{-302}$ \\
\bottomrule
\end{tabular}
\end{table}

\subsection{Proof of the classification}
Let $\mathcal K$ be the set of moduli in (K1), $\mathcal O$ the set in (K2), and $\mathcal C$ the set of moduli in Theorem~\ref{thm:P8} and Theorem~\ref{thm:more}. Appendix~\ref{app:status} lists every $3\le q\le 64$ with its basis, and shows that each lies in $\mathcal K\cup\mathcal O\cup\mathcal C$.

\begin{proof}[Proof of Corollary~\ref{cor:class}]
Let $q=n+1\in[3,64]$. If $q$ lies in the set described in (K2), that is, $15\mid q$ or $21\mid q$ or ($6\mid q$ and $q\ge12$), then $P_n$ has no UAM by Kang's theorem, and by Remark~\ref{rem:exact} such a $q$ has a parity collision. If it does not lie in that set, then by Remark~\ref{rem:exact} it has no parity collision, and Appendix~\ref{app:status} shows that $q\in\mathcal K\cup\mathcal C$, so $P_n$ has UAM, by Kang's theorem (K1) when $q\in\mathcal K$ and by Theorems~\ref{thm:P8} and~\ref{thm:more} when $q\in\mathcal C$. The second direction does not follow from the absence of a collision alone; it relies on this exhaustive combination of known and new cases.
\end{proof}

\section{Discussion and open problems}\label{sec:discussion}

The results are existence statements for finitely supported distributions. The proofs are computer-assisted, and they are rigorous provided the interval-arithmetic implementations are correct, which is why they were cross-checked. We make no claim that the supports are minimal, that the weights have closed forms, or that the distributions are practical. The larger certificates use times up to about 30000 and weights of order $10^{-6}$; these sizes come from the vertex solutions of the search and say little about how deep the target sits inside the convex hull. Proposition~\ref{prop:smooth} gives no explicit density.

Conjecture~\ref{conj:main} says that Kang's obstruction is the only one. For every undecided modulus $q\le57$ the search succeeded once its window was long enough, and each outcome was certified. In all of these cases the certificate places the target in the \emph{interior} of the convex hull of the coherence curve: the $R+1$ sampled coherence vectors are affinely independent and the target has strictly positive barycentric coordinates. No new obstruction appeared. A proof for all $q$ would have to show that the target lies in the convex hull of the coherence curve on the subtorus $\mathbb T_q$. This can be recast as a positive-definite extension problem on the group generated by the eigenvalues, and the rational relations among the $\theta_r$, such as $\theta_1=\theta_2+\theta_4$ at $q=9$, are where the difficulty lies.

Several questions remain. First, can Conjecture~\ref{conj:main} be proved or refuted? In particular, is there an obstruction that is not a parity collision, or an infinite family of moduli outside~(K1) with a uniform construction? Second, what is the minimum support size, and do fewer than $17$ times suffice for $q=9$? Third, is there a natural explicit sampling density on $P_8$? Fourth, the finite-certificate method works for any graph with finitely many Bohr frequencies, since Lemma~\ref{lem:expansion} is general; which other graph families admit UAM?

\section{Reproducibility}\label{sec:repro}

The ancillary files contain the times for each certified $q$ (\texttt{times\_q*.txt}, integers $m_j$ with $t_j=m_j/100$); \texttt{uam\_certificate.py}, the Arb certificate for any $q$ with an optional direct matrix-exponential check; \texttt{p8\_stdlib\_certificate.py}, the standard-library certificate for $q=9$; \texttt{crosscheck\_mpmath.py}; \texttt{collisions\_check.py}, the exact parity-collision test for $3\le q\le200$; \texttt{exact\_checks.py}, which verifies Example~\ref{ex:collision}, the relation $\theta_1=\theta_2+\theta_4$ with the rank statements of Section~\ref{sec:ramp}, and the independence claim for $q\le120$; \texttt{search\_times.py} and \texttt{export\_times.py}, the search of Section~\ref{sec:computation} and the conversion of its output into the time files, neither of which is needed for verification; and \texttt{make\_figures.py}, \texttt{p8\_report.py} and \texttt{collect.py}, which regenerate the figures, certificate metadata and tables from the supplied data. The file \texttt{CODE\_GUIDE.md} states which script produces which table and figure. A single command, \texttt{sh verify\_all.sh}, runs every check and ends with the line \texttt{ALL CHECKS PASSED}; \texttt{verify\_log.txt} is the output of one complete run, and \texttt{SHA256SUMS.txt} lists checksums of all source files. The software used is listed in Table~\ref{tab:env}.

The complete source code, exact rational time lists and verification scripts are available at
\url{https://github.com/YEETSHOCKING/UAM-in-Quantum-Walk/}. The repository contains the computational materials associated with this manuscript.

\begin{table}[ht]
\centering
\caption{Software environment of the reported runs.}\label{tab:env}
\small
\begin{tabular}{@{}ll@{\qquad}ll@{}}
\toprule
Python & 3.12.3 & NumPy & 2.5.4\\
python-flint (FLINT/Arb) & 0.9.0 (FLINT 3.6.0) & SciPy (with HiGHS) & 1.18.1\\
mpmath & 1.3.0 & SymPy & 1.14.0\\
Operating system & Ubuntu 24.04.5 LTS & Matplotlib & 3.11.2\\
\bottomrule
\end{tabular}
\end{table}

\appendix

\section{The certificate for \texorpdfstring{$P_8$}{P8}}\label{app:P8}

Table~\ref{tab:certP8} lists the seventeen times $t_j=m_j/100$ and the weights $w_j=(B^{-1}b)_j$. Each listed weight is within $10^{-30}$ of the exact value, since the certified enclosures are far narrower (Table~\ref{tab:quant}). The weights are defined by the linear system of Section~\ref{sec:P8}, not by these decimals.

\begin{table}[ht]
\centering
\caption{The certificate of Theorem~\ref{thm:P8}: times $t_j=m_j/100$ (exact) and weights $w_j$ to $30$ decimals.}\label{tab:certP8}
\small
\begin{tabular}{@{}rrl@{}}
\toprule
$j$ & $m_j$ & $w_j$\\
\midrule
1 & 77 & $0.083720577014677081941673219003$ \\
2 & 214 & $0.092347917707199529671291494963$ \\
3 & 332 & $0.040944310146601573178013905249$ \\
4 & 384 & $0.050446154594369290198520406347$ \\
5 & 1287 & $0.033307972216489005216447848708$ \\
6 & 1798 & $0.048259850370566471540518451367$ \\
7 & 3032 & $0.132029791797753631631348066569$ \\
8 & 4256 & $0.052475309666603555355839640224$ \\
9 & 6086 & $0.057986008942570970620267267521$ \\
10 & 6388 & $0.055129236744038183695951340189$ \\
11 & 6871 & $0.100457453313660696135158571694$ \\
12 & 7308 & $0.030508000820589918425782080096$ \\
13 & 8168 & $0.073619193729563853715380661041$ \\
14 & 8581 & $0.035281130065847217360187857530$ \\
15 & 9132 & $0.025906586629326917102750181162$ \\
16 & 9354 & $0.024579217925461554119847548690$ \\
17 & 9809 & $0.063001288314680550091021459647$ \\
\bottomrule
\end{tabular}
\end{table}

\section{Status of every modulus up to \texorpdfstring{$64$}{64}}\label{app:status}

Table~\ref{tab:status} gives the basis for each $q$: ``K1'' for Kang's positive theorem (with the form of $q$), ``Thm'' for a certificate of this paper, and ``K2'' for Kang's obstruction (with the divisors involved).

\begin{table}[ht]
\centering
\caption{Basis of the status of each $q$, $3\le q\le 64$.}\label{tab:status}
\footnotesize
\begin{tabular}{@{}rl@{\quad}rl@{\quad}rl@{\quad}rl@{}}
\toprule
3 & K1, prime & 19 & K1, prime & 35 & Thm & 51 & Thm \\
4 & K1, $2\cdot$prime & 20 & Thm & 36 & K2, 6 & 52 & Thm \\
5 & K1, prime & 21 & K2, 21 & 37 & K1, prime & 53 & K1, prime \\
6 & K1, $2\cdot$prime & 22 & K1, $2\cdot$prime & 38 & K1, $2\cdot$prime & 54 & K2, 6 \\
7 & K1, prime & 23 & K1, prime & 39 & Thm & 55 & Thm \\
8 & K1, $2^k$ & 24 & K2, 6 & 40 & Thm & 56 & Thm \\
9 & Thm & 25 & Thm & 41 & K1, prime & 57 & Thm \\
10 & K1, $2\cdot$prime & 26 & K1, $2\cdot$prime & 42 & K2, 6,21 & 58 & K1, $2\cdot$prime \\
11 & K1, prime & 27 & Thm & 43 & K1, prime & 59 & K1, prime \\
12 & K2, 6 & 28 & Thm & 44 & Thm & 60 & K2, 6,15 \\
13 & K1, prime & 29 & K1, prime & 45 & K2, 15 & 61 & K1, prime \\
14 & K1, $2\cdot$prime & 30 & K2, 6,15 & 46 & K1, $2\cdot$prime & 62 & K1, $2\cdot$prime \\
15 & K2, 15 & 31 & K1, prime & 47 & K1, prime & 63 & K2, 21 \\
16 & K1, $2^k$ & 32 & K1, $2^k$ & 48 & K2, 6 & 64 & K1, $2^k$ \\
17 & K1, prime & 33 & Thm & 49 & Thm &  &  \\
18 & K2, 6 & 34 & K1, $2\cdot$prime & 50 & Thm &  &  \\
\bottomrule
\end{tabular}
\end{table}


\end{document}